\documentclass{blois}

\usepackage{amsmath} 
\usepackage{tikz}
\usetikzlibrary{shapes,arrows,positioning,automata,backgrounds,calc,er,patterns}
\usepackage[compat=1.1.0]{tikz-feynman}

\def\be{\begin{equation}}
\def\ee{\end{equation}}
\def\bea{\begin{eqnarray}}
\def\eea{\end{eqnarray}}

\begin{document}
\vspace*{4cm}

%\maketitle

\begin{center}
   {\bf Enhanced di-Higgs production from TeV-scale HNL at future lepton colliders \par} 
   \vskip 2em                  

{\small\rm E. Pinsard $^\text{a}$, J.~Kriewald $^\text{b}$, A.~M.~Teixeira $^\text{c}$ \\
\it $^\text{a}$ Physik-Institut, Universit\"at Z\"urich, CH-8057 Z\"urich, Switzerland
\\ $^\text{b}$ {Jožef Stefan Institut, Jamova Cesta 39, P. O. Box 3000, 1001 Ljubljana, Slovenia}
\\ $^\text{c}$ Laboratoire de Physique de Clermont Auvergne (UMR 6533), CNRS/IN2P3,\\
Univ. Clermont Auvergne, 4 Av. Blaise Pascal, 63178 Aubi\`ere Cedex,
France}
\end{center} 

\vspace{0.8em}
\abstracts{
We investigate the impact of heavy neutral leptons on the rare di-Higgs production process $\ell^+\ell^- \to hh$ at future high-energy lepton colliders~\cite{Kriewald:2025bui}.
Working within the Inverse Seesaw framework, we show that TeV-scale sterile neutrinos can significantly enhance the production cross-section, up to a factor 60. We further demonstrate the complementarity between di-Higgs production and electroweak precision observables, illustrating how future lepton colliders can probe heavy neutral lepton scenarios even in the absence of charged lepton flavour violation.}

\section{Introduction}

Heavy neutral leptons (HNL) are one of the simplest and most motivated extensions of the Standard Model (SM), arising naturally in many scenarios accounting for neutrino masses and mixings. 
Among them, the Inverse Seesaw (ISS)~\cite{Schechter:1980gr,Gronau:1984ct,Mohapatra:1986bd} is particularly appealing as it allows for TeV-scale sterile neutrinos with sizeable active-sterile mixings. Such a framework can induce significant effects in flavour and electroweak precision observables while remaining directly testable at future colliders.

Future lepton colliders will provide an unprecedented opportunity to explore the Higgs sector, while simultaneously offering an ideal environment to search for New Physics. In this context, di-Higgs production constitutes a particularly promising probe. Although the dominant production channels are already present at tree level, the main contributions to the process $\ell^+\ell^- \to hh$ arise at higher-order in the SM, making it sensitive to new particles propagating in the loops.

In this work, we have investigated the impact of HNL on the $\ell^+\ell^- \to hh$ cross-section at future electron and muon colliders. As an illustrative example, we perform our numerical analysis within the ISS(3,3) framework and explore the probing potential of future lepton collider facilities.

\section{Di-Higgs production at future lepton colliders}

\begin{figure}[h!]
\centerline{\includegraphics[width=0.3\linewidth]{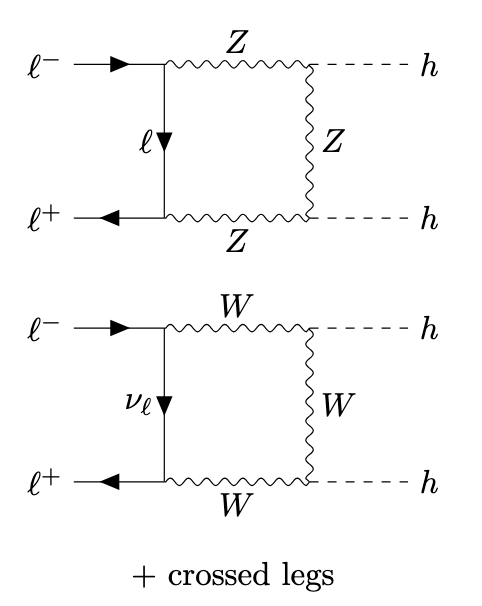}
\hspace{10mm}\includegraphics[width=0.48\linewidth]{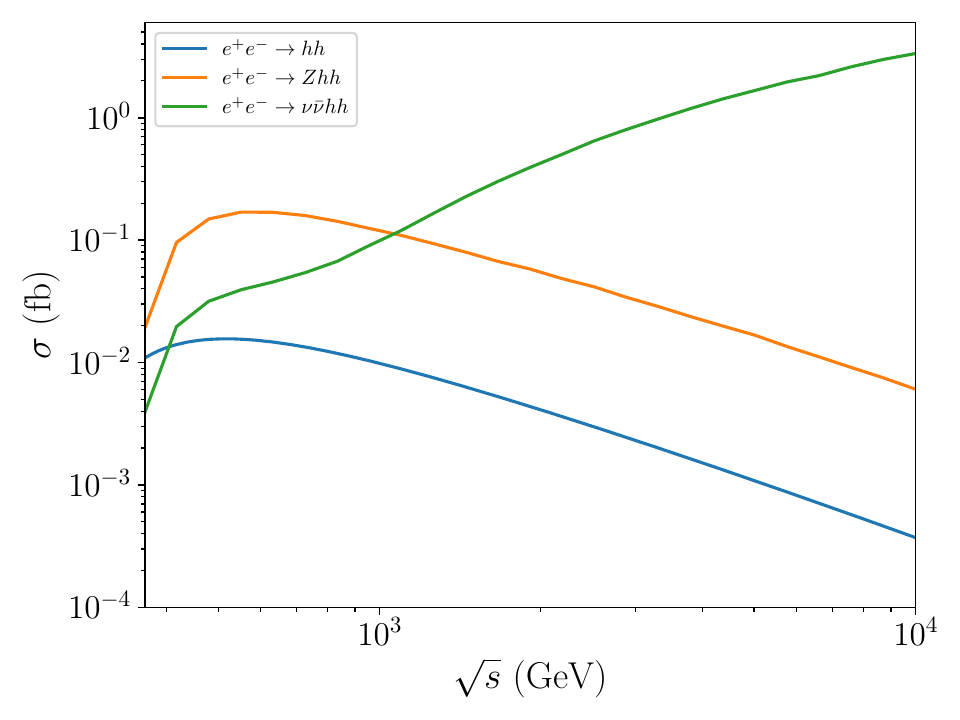}}
\caption[]{Left panel: Feynman diagrams of the SM one-loop contribution to $\ell^+\ell^- \to hh$ (in unitary gauge).
Right panel: cross-section predictions for several SM di-Higgs production modes at lepton colliders as a function of the centre-of-mass energy, $\sqrt{s}$.}
\label{fig:SM}
\end{figure}

In the SM, di-Higgs production at electron colliders can occur via ``double vector boson fusion'' $e^+e^-\to W^+W^-\to h h\nu\nu$ and ``double Higgs-strahlung'' $e^+e^-\to Z hh$. 
The process $e^+e^- \to hh$ is, in the limit of vanishing electron mass, loop-induced and therefore suppressed. Moreover, the loop contributions from $\gamma^*$- and $Z^*$-mediated amplitudes vanish, leaving the box diagrams shown in Fig.~\ref{fig:SM} as the dominant SM contributions. 

As illustrated in the right panel of Fig.~\ref{fig:SM}, the resulting cross-section is considerably smaller than those of the other di-Higgs production channels over the energy range relevant for future lepton colliders.
Nevertheless, $e^+e^-\to h h$ exhibits very distinctive pseudo-rapidity and transverse-momentum distributions, making it possible to distinguish from the competing production modes despite its comparatively small cross-section.

The suppression of the SM contribution renders di-Higgs production sensitive to new particles. This is especially true for constructions explicitly violating CP in the $\gamma,Z\to hh$ interactions, or which contribute through box diagrams. 
Interestingly, HNL can contribute to both. 

We thus have computed the complete set of one-loop diagrams contributing to di-Higgs production\footnote{Detailed analytical results can be found in~\cite{Kriewald:2025bui}.} and found that the dominant HNL contribution originates from box diagrams involving one heavy sterile neutrino and three $W$ bosons. The other contributions are suppressed by charged lepton masses or by the neutrino mixing matrix. Consequently, the kinematical distributions  remain similar to those of the SM, while the total production rate can be substantially enhanced.

As an explicit realisation encompassing HNL, we consider the ISS(3,3) mechanism\footnote{While the numerical results presented here rely on an ISS(3,3) realisation, the qualitative conclusions remain valid for a broader class of HNL models with enlarged leptonic mixings.}, which extends the SM via three generations of right-handed neutrinos and three additional sterile fermions. 
To efficiently explore the parameter space, we rely on the parametrisation introduced in~\cite{Kriewald:2024rlg} and focus on charged lepton flavour conserving (LFC) regimes, up to oscillation data.

Finally, we investigate the prospects for several future colliders, including the FCC-ee~\cite{FCC:2025lpp} operating at the $t\bar{t}$ threshold, a Linear Collider facility~\cite{LinearCollider:2025lya,LinearColliderVision:2025hlt,CLICdp:2018cto} at $\sqrt{s}=1$ and $3$~TeV, a hypothetical plasma wake-field accelerator~\cite{2503.20214} at $10$~TeV, and a future Muon Collider~\cite{MuonCollider:2022xlm,Accettura:2023ked,MuCoL:2025quu} with $\sqrt{s}=3$ and $10$~TeV.

\section{Results}
\subsection{Enhanced ${\sigma(\ell^+ \ell^- \to hh)}$ at electron and muon colliders}

\begin{figure}[h!]
\centerline{
\includegraphics[width=0.67\linewidth]{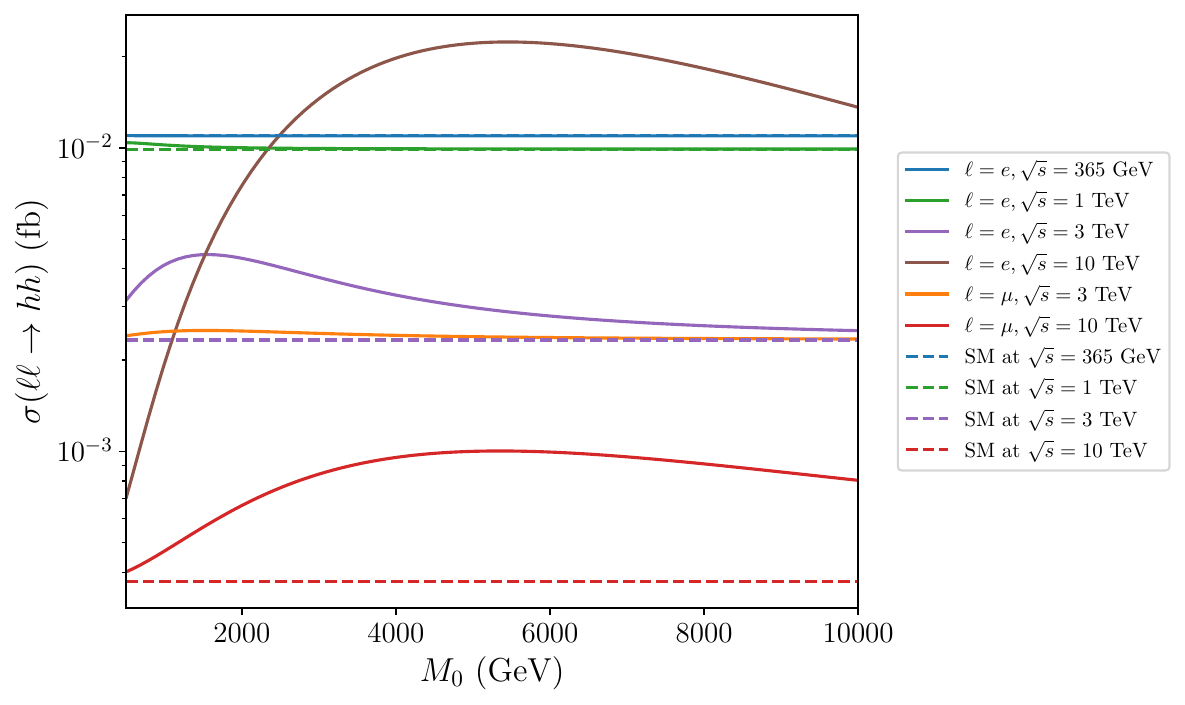}}
\caption[]{Cross-section for $\ell \ell \to hh$ production (in fb) as a function of the degenerate heavy neutrino mass ($M_0$, in GeV), for $\sqrt{s}=365$~GeV, 1~TeV, 3~TeV and 10~TeV, and colliding electron or muon beams. Full (dashed) lines correspond to the total (SM) contributions to the di-Higgs production cross-section.}
\label{fig:sig_vs_m}
\end{figure}

The dependence of the di-Higgs production cross-section on the heavy neutrino mass $M_0$ is shown in Fig.~\ref{fig:sig_vs_m}. At low centre-of-mass energies ($\sqrt{s} \leq 1$ TeV), the HNL contributions remain small, leading to deviations from the SM prediction at the percent-level. 
As the collider energy increases, the impact of HNL becomes progressively more pronounced, and at $\sqrt{s}=3$~TeV, sizeable enhancements are possible. For an electron collider, the production cross-section can reach approximately twice the SM value for heavy neutrino masses around $1{-}2$~TeV. The enhancement grows even further at higher energies, with a maximum when the heavy neutrino mass approaches $M_0\simeq\sqrt{s}/2$.

The most striking effects arise at a $10$~TeV electron collider, where the di-Higgs production cross-section can be enhanced by up to a factor $60$ with respect to the SM prediction. In contrast, the corresponding enhancement at a $10$~TeV muon collider is limited to about a factor of $3$. This difference originates from the stronger experimental constraints on the active-sterile mixings in the muon sector, which considerably reduce the allowed HNL contribution.

Remarkably, significant enhancements of the production rates remain possible even when charged lepton flavour violation is absent or when the heavy sterile states are too massive to be directly produced. Di-Higgs production therefore offers sensitivity to regions of parameter space that are difficult to access through conventional direct searches.

\subsection{Complementarity with electroweak precision observables}

In general, heavy neutral leptons with sizeable mixings to active neutrinos can lead to substantial contributions to LFC boson decays and to electroweak precision observables. It is therefore important to assess the complementarity between these precision probes and di-Higgs production at future lepton colliders.

\begin{figure}[h!]
\centerline{\includegraphics[width=0.48\linewidth]{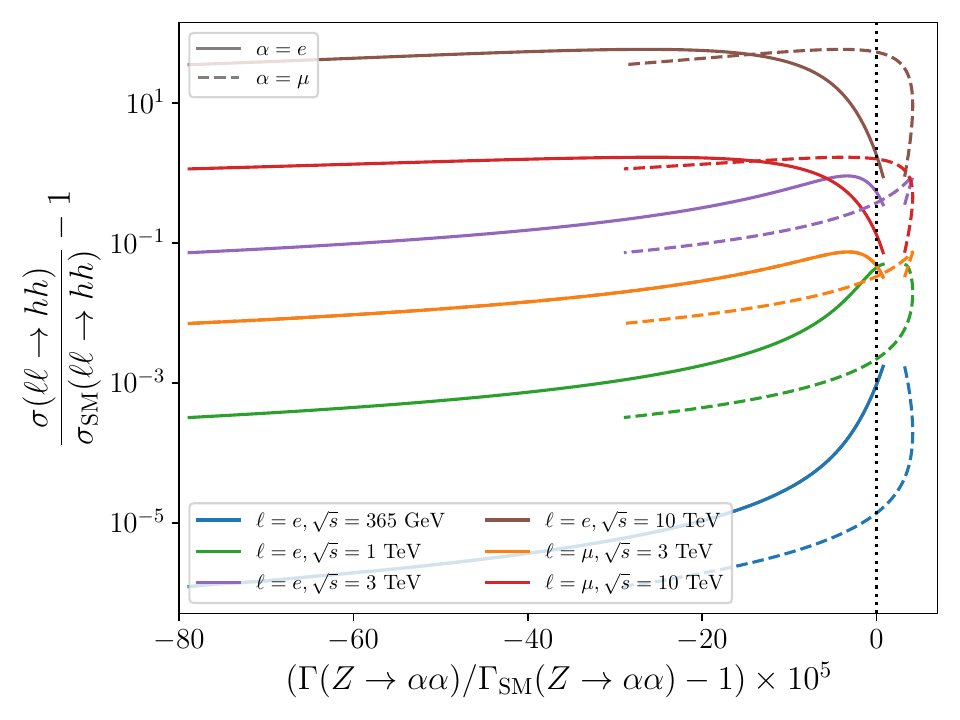} \hfill \includegraphics[width=0.48\linewidth]{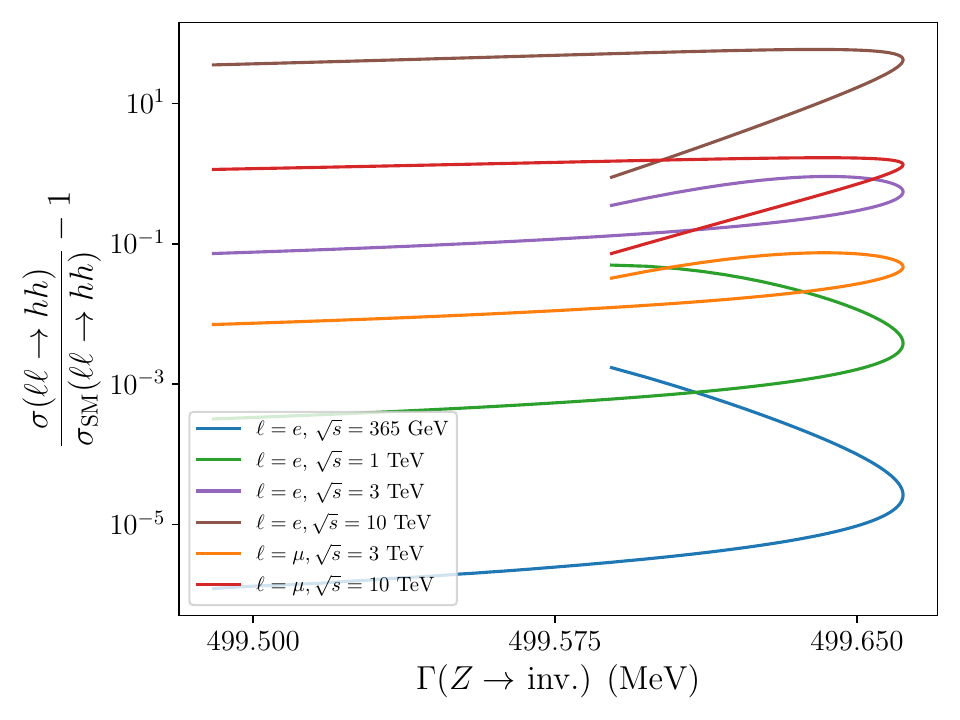}}
\caption[]{Left panel: relative deviations of $\sigma(\ell \ell \to hh)$  with respect to the SM prediction versus the relative deviations in $Z\to \alpha\alpha$ for $\alpha=e$ (solid lines) and $\alpha=\mu$ (dashed lines). Right panel: relative deviations of $\sigma(\ell \ell \to hh)$ as a function of the loop-corrected invisible $Z$ decay width, $\Gamma(Z\to\mathrm{inv}.)$.}
\label{fig:Zll_Zinv}\end{figure}

The left panel of Fig.~\ref{fig:Zll_Zinv} illustrates the correlation between the HNL-induced enhancement of the di-Higgs production cross-section and the corresponding deviation in the $Z\to\ell\ell$ decay. 
For all the possible enhancements of $\sigma(\ell^+\ell^- \to hh)$, HNL can also induce destructive interferences in LFC $Z$ decays, leading to a suppression of the decay rate at the level of $\mathcal{O}(10^{-4})$. 
Although small, such deviations could become experimentally accessible in view of the expected precision of FCC-ee.
Conversely, important enhancements of the di-Higgs production rate remain possible even in the absence of observable deviations in LFC $Z$ or Higgs decays~\cite{Kriewald:2025bui}. This highlights the complementarity between di-Higgs production and measurements performed at the $Z$ pole.

The right panel of Fig.~\ref{fig:Zll_Zinv} displays the correlation between the enhancement of $\sigma(\ell^+\ell^- \to hh)$ and the invisible $Z$ decay width. Heavy sterile neutrinos typically predict a reduction of $\Gamma(Z\to\mathrm{inv.})$, a behaviour that is consistently recovered in our analysis even for scenarios leading to sizeable enhancements of the di-Higgs production cross-section.
Future measurements at FCC-ee are expected to substantially improve the sensitivity to $\Gamma(Z\to\mathrm{inv.})$, providing an independent probe of the same parameter space.
Nevertheless, significant enhancements of $\ell^+\ell^- \to hh$ may still occur in regions where deviations in other lepton flavour conserving and in  precision observables remain extremely small. Di-Higgs production therefore allows to probe complementary regions of the parameter space that may be difficult to access through precision tests alone.

Overall, these results emphasise the strong complementarity between precision measurements at the $Z$ pole and di-Higgs production at future high-energy lepton colliders, together providing a powerful strategy to explore heavy neutral lepton scenarios.

\section{Conclusion}

We have investigated the impact of heavy neutral leptons on the loop-induced process $\ell^+\ell^- \to hh$ at future high-energy lepton colliders. Using the ISS(3,3) framework as an illustrative example, we have shown that TeV-scale sterile neutrinos can significantly enhance the production cross-section with respect to the Standard Model prediction.

The effect becomes particularly important at multi-TeV centre-of-mass energies, where enhancements of up to a factor 60 can be achieved for plasma wake-field accelerators. 
Such large deviations can arise even in the absence of contributions to charged lepton flavour violating observables, which are usually among the most sensitive probes of the ISS. This demonstrates that di-Higgs production constitutes a powerful and complementary probe of HNL constructions.

We have further explored the interplay between di-Higgs production and the invisible $Z$ width. While future precision measurements at FCC-ee will provide stringent constraints on the HNL parameter space, our results show that sizeable enhancements of $\ell^+\ell^- \to hh$ remain possible even in regions where deviations in precision observables are small.
The combination of precision measurements at the $Z$ pole with searches for enhanced di-Higgs production at future high-energy lepton colliders therefore offers a complementary strategy to probe heavy neutral lepton extensions.

\end{document}